\documentclass[aps,prl,reprint,superscriptaddress,amsmath,amssymb,longbibliography,floatfix]{revtex4-2}

\usepackage[T1]{fontenc}
\usepackage{microtype}
\usepackage{bm}
\usepackage{xcolor}
\usepackage[hidelinks]{hyperref}

\newcommand{\dd}{\mathrm d}
\newcommand{\cJ}{\mathcal J}

\newcommand{\cL}{\mathcal L}
\newcommand{\Ord}{\mathcal O}
\newcommand{\CA}{C_A}

\newcommand{\eq}[1]{Eq.~(\ref{#1})}
\newcommand{\beq}{\begin{eqnarray}}
\newcommand{\eeq}{\end{eqnarray}}

\newcommand{\lam}{\lambda}

\newcommand{\Zij}{D_{ij}}

\begin{document}

\title{A celestial WZW model for loop corrections to soft gluon currents}

\author{Lorenzo Magnea}
\affiliation{Dipartimento di Fisica, Universit\`a di Torino, and INFN, Sezione di Torino,
Via Pietro Giuria 1, I-10125 Torino, Italy}
\author{Gabriel Marin}
\affiliation{Dipartimento di Fisica, Universit\`a di Torino, and INFN, Sezione di Torino,
Via Pietro Giuria 1, I-10125 Torino, Italy}
\author{Enrico Zunino}
\affiliation{Higgs Centre for Theoretical Physics, School of Physics and Astronomy,
The University of Edinburgh, Edinburgh EH9 3FD, United Kingdom}
\date{\today}

\begin{abstract}
Celestial holography derives tree-level soft theorems for gauge theories and gravity 
from Ward identities for celestial currents. For non-abelian theories, soft theorems
have quantum corrections, which are completely known up to two loops. Matching these 
bulk perturbative results to a generic interacting theory of adjoint scalars, we 
identify the celestial theory as a perturbative Wess--Zumino--Witten model, with 
a celestial current obtained by an adjoint rotation of the affine current. Correlators 
of the celestial current reproduce the double pole and the complete angular dependence 
of the single pole at one loop, while at two loops the leading poles precisely select 
the correct Wess--Zumino--Witten couplings, and the expected colour and logarithmic 
structures are generated.
\end{abstract}

\maketitle


\section{Introduction}
\label{intro}
\vspace{-4mm}


Celestial holography seeks a description of scattering amplitudes in $d=4$
in terms of operators on the sphere of null directions~\cite{Strominger:2017,
PasterskiLectures:2021,McLoughlinReview:2022}. This celestial description is deeply 
rooted in the infrared properties of gauge theories and gravity: in this framework, the 
long-distance structure of massless radiation is encoded in classical asymptotic gauge 
symmetries acting on the celestial sphere; the Ward identities for these symmetries reproduce 
the soft theorems, manifesting the universality of soft radiation~\cite{Weinberg:1965nx},
and linking bulk soft currents to celestial conserved currents; infrared singularities
are mapped to transitions between different asymptotic vacua, and they source memory 
effects, which are in principle experimentally accessible.

For electrodynamics with massive matter, and for gravity, soft currents are tree-level 
exact (for QED with massless fermions, see however Ref.~\cite{Ma:2023gir}), and it can 
be expected that classical asymptotic symmetries may suffice to capture the full infrared 
behaviour of the bulk theory. The case of non-abelian gauge theories is more intricate: 
soft currents are known to have quantum corrections, which have been explicitly computed 
in full generality at one loop~\cite{BernDelDucaKilgoreSchmidt:1999,CataniGrazzini:2000} 
and at two loops~\cite{LiZhu:2013,DuhrGehrmann:2013,Dixon:2020}, and are partially known
at three loops~\cite{Chen:2023hmk,Herzog:2023sgb}. In the context of celestial holography, 
tree-level gluon currents, have been widely studied (see, for example,~\cite{Strominger:2014,
HeMitraStrominger:2016,PasterskiGluon:2017,Fan:2019,PateRaclariuStrominger:2019}), but to 
what extent non-abelian quantum corrections could be accessible in the celestial framework 
has so far remained an open problem (see~\cite{Bhardwaj:2022,Krishna:2024,BhardwajSrikant:2024} 
for one-loop OPEs and soft currents). In the slightly different context of fixed-angle scattering 
amplitudes, the accessibility of quantum correction was demonstrated in 
Ref.~\cite{Magnea:2021}, where it was shown that colour-dipole correlations in the 
infrared factor of $n$-point massless amplitudes can be computed by a correlator of 
vertex operators in a theory of free bosons on the celestial sphere, to all orders in 
bulk perturbation theory. Corrections involving higher colour multipoles are known to 
be non-vanishing starting at three loops ~\cite{Almelid:2015jia}. This strongly suggests 
that an interacting theory of Lie-algebra valued scalar fields on the sphere might encode 
those corrections to all orders. The possibility of using high-order bulk data to pinpoint 
such a celestial theory was explored in Ref.~\cite{MagneaZunino:2026}, where single and 
multiple non-abelian currents were studied, and the possibility of unconventional structures 
for the OPE of celestial currents was raised.

Identifying a celestial theory encoding quantum corrections to soft anomalous dimensions 
and to soft currents is not merely a question of theoretical interest: such a theory 
would provide concrete computational tools to determine the infrared behaviour of 
non-abelian scattering amplitudes beyond what is currently known, and possibly to 
all orders, bypassing increasingly intricate Feynman diagram calculations. Such 
computational tools, in turn, would have a direct impact on precision collider 
phenomenology.

In this paper we take an important step in this direction. Using an effective field 
theory approach, we start with an effective action for adjoint scalars on the celestial 
sphere, including up to quartic interactions, consistent with the known structure of
gauge-theory radiative corrections and with the perturbative expansion of a WZW 
action~\cite{deWit:1993}, but with generic couplings. Similarly, we define a celestial 
current with the same operator content as the WZW affine current, including up to cubic 
interactions, with generic couplings. We then compute perturbatively a correlator of 
vertex operators with a current insertion, and we match the results to known expressions 
for the single soft-gluon current at one and two loops. The matching uniquely identifies 
the celestial theory as a WZW model with an unconventional field normalisation, up to the 
relevant order, and it fixes the form of the celestial current as an adjoint rotation of 
the affine current. This field-dependent rotation is responsible for the violation of 
holomorphic factorisation, which indeed is broken in the bulk.

Our results are the first example of a computation of quantum corrections to non-abelian 
soft currents by means of a specific interacting celestial theory, away from OPE limits 
(see~\cite{CostelloPaquette:2022,Costello:2025} for related work in special cases). They 
may open the way to high-order gauge theory calculations beyond current reach, through the 
application of powerful CFT tools to the four-dimensional theory.


\section{Soft gluons on the celestial sphere}
\label{NonAbRad}
\vspace{-3mm}


Massless fixed-angle gauge amplitudes factor into an infrared-singular colour operator and 
a finite hard amplitude (for a review, see~\cite{Agarwal:2023}). The infrared factor is 
determined by a soft anomalous dimension matrix (SAD), whose colour-dipole part is known 
to all orders~\cite{BecherNeubert:2009,GardiMagnea:2009}, while further colour multipoles 
contribute at high orders, starting with quadrupoles at three loops~\cite{Almelid:2015jia}. 
Colour correlations in the SAD arise exclusively from soft gluon interactions, and are generated 
by a correlator of semi-infinite Wilson lines, emerging from the hard interaction at the 
origin, and directed along the classical trajectories of the hard particles~\cite{Agarwal:2023}. 
The Wilson lines identify marked points on the celestial sphere, and the SAD acquires an elegant 
and transparent form in celestial coordinates. Dipole contributions to the SAD can be computed 
from a theory of free adjoint bosons on the sphere, representing each hard particle by a 
vertex operator
\beq
\label{vertop}
  V (z_i, \bar z_i) \, = \, :\exp \big[ {\rm i} \kappa T_i^a \phi_a (z_i,\bar z_i) 
  \big] : \, ,
\eeq
where the colons denote normal ordering and $T_i^a$ is the colour generator for particle 
$i$. The correlator $\langle \mathcal V_n \rangle \equiv \langle \prod_{i=1}^n V(z_i, \bar z_i) 
\rangle$ then yields the dipole contribution to the infrared factor of the $n$-point amplitude, 
to all orders, up to corrections involving commutators of colour generators~\cite{Magnea:2021}.
Matching to the bulk links the field normalization $\kappa$ with the integrated cusp anomalous 
dimension: $\kappa$ contains all dependence on the gauge coupling and on the regulator, as seen
in \eq{eq:K} below.

Soft gluon emissions from a hard scattering event obey a different form of factorization,
characterized by a gauge-invariant soft gluon current. Specifically, the radiative amplitude 
with $n$ hard coloured particles with momenta $p_i$ and one soft gluon with momentum $q$ and 
polarization $\lambda$ factorizes, at leading power in $q$, as
\beq
\label{factamplsingreal}
  {\cal A}_{\, n + 1}^\lam \big( q; p_i\big) \, = \,  
  \varepsilon^{\lam} (q) \cdot {\bf J} \big( q, \beta_i \big) \, 
  {\cal A}_n \big( p_i \big) \, ,
\eeq
where the scale invariance of the current was used to replace the momenta $p_i$ with
dimensionless velocities $\beta_i$, and the boldface font is used to denote colour
operators acting on the non-radiative amplitude ${\cal A}_n$. At tree level, 
\beq
\label{softglu0}
  {\bf J}^{\mu (0)} (q) \, = \,  \sum_{i = 1}^n  \, 
  \frac{\beta_i^\mu}{\beta_i \cdot q} \, \, {\bf T}_i \, ,
\eeq
where the colour operators ${\bf T}_i$ act as generators on leg $i$ leaving other 
legs untouched. Colour conservation is encoded as $\sum_i {\bf T}_i = 0$ when the 
current acts on a gauge singlet: this guarantees transversality, $q \cdot {\bf J}(q) 
= 0$. \eq{softglu0} is reproduced by the Ward identity for the conserved asymptotic 
current~\cite{Strominger:2014,HeMitraStrominger:2016}, or by taking the conformally 
soft limit of a celestial gluon insertion~\cite{Fan:2019,PateRaclariuStrominger:2019}. 
In the free theory of \cite{Magnea:2021}, tree-level soft-gluon emission is described 
by the insertion of the free current $j_z^a (z) = \partial \phi^a(z)$ in the correlator 
${\mathcal V}_n$. In our normalization,
\beq
\label{eq:free-soft-current}
  \frac{4 \pi i}{\kappa} \big\langle j_z^a(z) \mathcal V_n \big\rangle 
  \big( \langle \mathcal V_n \rangle \big)^{-1} \, = \, 
  \sum_{i=1}^n \frac{T_i^a}{z - z_i} + \Ord(\kappa^2) \, ,
\eeq
and similarly for the anti-holomorphic current. In \eq{eq:free-soft-current} we chose 
to multiply times the inverse of the correlator from the right, $z$ is the coordinate 
of the soft-gluon insertion on the sphere, and the poles at $z = z_i$ are the collinear 
poles of \eq{softglu0}; the presence of a soft pole in the gluon energy is forbidden 
by scale invariance, and it does not appear because the celestial current is defined 
including a power of the energy~\cite{Strominger:2014}.


\section{Interacting celestial bosons}
\label{InterBos}
\vspace{-3mm}


We wish to explore the possibility of reproducing quantum corrections to the tree-level
soft gluon current, \eq{softglu0}, in the context of a celestial interacting theory of 
adjoint scalars, generalizing the ideas of Ref.~\cite{Magnea:2021}. To this end, we
construct a perturbative effective action, including up to quartic interactions compatible
with the structure of the bulk gauge theory. We write
\beq
\label{EffAct}
  S[\phi] \, = \, S_0[\phi] + S_3[\phi] + S_4[\phi] + \ldots
\eeq
with the free action
\beq
\label{eq:free-action}
  S_0[\phi] \, = \, \frac12 \int \dd^2x \, \partial_\mu \phi^a \partial^\mu \phi_a
  \, = \, 2 \! \int \dd^2w \, \partial \phi^a \bar\partial \phi^a \, ,
\eeq
where $w = x^1 + {\rm i} x^2$ and $\dd^2w = \dd x^1 \dd x^2$. The interaction terms, 
in complex coordinates, read
\beq
\label{eq:action}
  S_3[\phi] & = & - \frac{2}{3} \, \lambda_1 \int \dd^2w \, f^{abc} \phi^a \bar\partial 
  \phi^b \partial\phi^c \, , \nonumber \\
  S_4[\phi] & = & - \dfrac{\lambda_{2}}{6} \int d^{2}w\, f^{abc} f^{ade} \phi^{b}
  \phi^{d} \partial\phi^{c} \bar{\partial} \phi^{e} \, ,
\eeq
and the colour generators obey
\beq
\label{normgen}
  [T_i^a,T_j^b] \, = \, {\rm i} f^{abc} T_i^c \delta_{ij} \, , \qquad
  f^{acd}f^{bcd} \, = \, \CA \delta^{ab} \, .
\eeq
From \eq{eq:free-action}, the free propagator on the plane is
\beq
\label{eq:free-propagator}
  \langle \phi^a (z,\bar z) \phi^b (w,\bar w) \rangle_0
  \, = \, - \frac{\delta^{ab}}{4\pi} \, \log \big( \mu^2|z-w|^2 \big) \, ,
\eeq
where $\mu$ is a reference scale. We selected interactions involving only the 
structure constants $f_{abc}$, discarding possible Bose-symmetric terms such as $d^{abc} 
\phi_a \phi_b \phi_c$, which cannot arise at low orders in the gauge theory. The action must 
contain also higher-point interactions, to match the presence of multi-pole colour correlation 
at high orders. In the bulk, however, connecting $n$ Wilson lines requires $2 n - 2$ powers 
of the gauge coupling, and we expect multi-point celestial interactions to be similarly 
suppressed. The interactions in \eq{eq:action} match those appearing in the WZW 
expansion, to fourth order in the fields~\cite{deWit:1993}.

For the celestial soft current, we borrow the structure of the Noether current for a WZW 
action of the form of \eq{eq:action}, but once again with arbitrary coefficients, to be 
determined by matching. We define then
\beq
\label{eq:current}
  \mathfrak j_z^a(z) & = & \partial \phi^a + j_1 f^{abc} :\phi^b \partial \phi^c :
  \nonumber \\
  & & \hspace{5mm} 
  + \, j_2 f^{abe} f^{cde} :\phi^b \phi^c \partial \phi^d: \, ,
\eeq
where all fields are evaluated at $z$. Setting $j_1 = \lambda_1/2$ and $j_2 = \lambda_2/6$, 
with $\lambda_2 = \lambda_1^2$, reproduces the Noether current. With these definitions, 
we wish to compute the normalized correlator
\beq
\label{eq:observable}
  \cJ^a_n (z) \, =  \, \frac{4\pi i}{\kappa} \, 
  \big\langle \mathfrak j_z^a(z) \mathcal V_n \big\rangle
  \bigl( \langle \mathcal V_n \rangle \bigr)^{-1} \, ,
\eeq
where, as above, the inverse acts on the right in the tensor product of the hard colour 
spaces. Our goal is now to expand $\cJ^a_n$ perturbatively in powers of the constant 
$\kappa$, which in turn admits an expansion in powers of the gauge coupling. Based on 
\eq{eq:free-soft-current}, we will match this expansion to the perturbative expansion 
of the bulk soft current. The coefficients $\lambda_1$ and $j_1$ are of order $\kappa$, 
and $\lambda_2$ and $j_2$ of order $\kappa^2$. We therefore introduce
\beq
\label{normconst}
  \rho_{\lambda_1} = \frac{\lambda_1}{\kappa} \, , \quad
  \rho_{j_1} = \frac{j_1}{\kappa} \, , \quad 
  \rho_{\lambda_2} = \frac{\lambda_2}{\kappa^2} \, , \quad
  \rho_{j_2} = \frac{j_2}{\kappa^2} \, ,
\eeq
and we write the perturbative expansion of $\cJ^a_n$ as
\beq
\label{eq:expansion}
 \cJ^a_n \, = \, \cJ_{n, 0}^a + \eta \cJ_{n, 1}^a + \eta^2 \cJ_{n, 2}^a + \ldots \, ,
\eeq
with $\eta \equiv \kappa^2/(4\pi)$. At tree level
\beq
\label{eq:expansion0}
 \cJ_{n, 0}^a (z) \, = \, \sum_{i = 1}^n \frac{T_i^a}{z-z_i} \, .
\eeq
Taking into account the prefactor in \eq{eq:observable}, the leading correction $\cJ_{n, 1}^a(z)$ 
will collect terms ${\cal O}(\kappa^3)$, and $\cJ_{n, 2}^a(z)$ will collect terms ${\cal O}
(\kappa^5)$.


\section{The one-loop soft gluon current}
\label{OLoSoG}
\vspace{-3mm}


We now turn to the evaluation of \eq{eq:observable}. To match the one-loop gauge-theory 
result, we need to collect all terms of weight $\kappa^3 \sim g_s^3$. A detailed examination 
of the perturbative expansion of \eq{eq:observable} (see~\cite{Magnea:2027}) shows that,
at this order, the quartic term in the action and the trilinear term in the current
could only contribute through contractions inside a single normal-ordered insertion, 
or resulting in disconnected terms, where the soft insertion is not attached to any
hard emitter. We can therefore discard the contributions proportional to $j_2$ and 
$\lambda_2$, which simplifies the calculation considerably. The remaining coupling 
sectors contributing to $\cJ_{n, 1}^a$ are presented in Table~\ref{tab:sectors}, in 
decreasing order for the number of hard operators involved. Note that connected 
contributions involving the free-field current do not vanish: combining numerator 
and denominator of \eq{eq:observable} yields a set of commutators of colour operators,
contributing terms proportional to structure constants, of the same kind as those
arising from the $\lambda_1$ and $j_1$ interactions.

\begin{table}[tb]
 \caption{Classification of contributions to the one-loop soft current, by the number 
 $h$ of hard fields, the contributing operator insertions, and the type of celestial 
 diagram.}
 \label{tab:sectors}
 \begin{ruledtabular}
 \begin{tabular}{lcll}
 Coupling & $h$ & Origin & Diagram \\
 \hline
 $\kappa^3$ & 3 & Free current & Tree \\
 $j_1 \kappa^2$ & 2 & One bilinear current & Tree \\
 $\lambda_1 \kappa^2$ & 2 & One cubic vertex & Tree \\
 $j_1 \lambda_1 \kappa$ & 1 & One current and one vertex & Loop \\
 $\lambda_1^2 \kappa$ & 1 & Two cubic vertices & Loop
 \end{tabular}
 \end{ruledtabular}
\end{table}

We anticipate a crucial aspect of the calculation: as seen in Table~\ref{tab:sectors},
contributions proportional to $j_1 \lambda_1 \kappa$ and to $\lambda_1^2 \kappa$ involve
celestial loop diagrams. More precisely, diagrams with one current insertion and one
cubic vertex, and diagrams with two cubic vertices, contain a `bubble' integral with
two propagators, each given by \eq{eq:free-propagator} or its derivatives. The ensuing 
contributions are ultraviolet divergent in $d = 2$ and require regularization. Physically,
the divergent terms arise when the location of the cubic vertex on the sphere, $w$, 
approaches the current insertion point $z$, or when two cubic vertices at locations 
$w_1$ and $w_2$ coincide. These are UV divergences in coordinate space, and are naturally
interpreted as collinear divergences in the bulk theory. Consistently with the standard
choice for the bulk, we regulate the divergent celestial diagrams with dimensional 
regularization, but we do not assume a priori a connection between the bulk 
and boundary dimensional parameters and scales. Thus we set $d = 2 - 2 \delta$ for 
integrals on the sphere, and we use the euclidean propagator
\beq
\label{eq:chi}
  G_\delta(x) & = & \bigg( \frac{{\rm e}^{-\gamma_E} \mu^2}{\pi} \bigg)^{\! \delta}
     \int\frac{\dd^d p}{(2\pi)^d}\frac{e^{ip\cdot x}}{p^2} \nonumber \\
  & = & \frac{\Gamma(-\delta)}{4\pi}({\rm e}^{-\gamma_E}\mu^2 x^2)^\delta
  \, \equiv \,  -\frac{\chi_\delta(|x|)}{4\pi\delta} \, ,
\eeq
where $\chi_\delta(r) = \Gamma(1-\delta)({\rm e}^{-\gamma_E} \mu^2 r^2)^\delta$.
The factor ${\rm e}^{-\gamma_E}$ gives the finite term $-\log(\mu^2 x^2)/(4\pi)$,
with the same scale as in \eq{eq:free-propagator}. We note that different flavours 
of dimensional regularization will change the Laurent coefficients: for example, one 
may opt to use \eq{eq:chi} for every propagator in the diagram (which is our choice), 
or only for loop propagators; in addition, one may choose different prescriptions for 
the two-dimensional antisymmetric tensor $\epsilon^{\mu \nu}$ that appears in the 
definition of $S_3$ in cartesian coordinates~\cite{deWit:1993,Besken:2018zro} (we keep 
it in $d=2$); integrations over the locations of vertices on the sphere are also 
continued to $d = 2 - 2 \delta$. Finally, in this scheme, the normalization of 
the tree-level result to \eq{eq:expansion0} requires dividing by the prefactor 
$\chi_\delta(|z - z_i|)$ for each external leg: this affects colour-uncorrelated 
and subleading terms that we do not currently control.

We now have all the ingredients for the calculation. To display the result 
in compact form we introduce
\begin{gather}
\label{eq:notation}
  D_i \, = \, \frac1{z - z_i} \, , \quad \Zij \, = \, D_i - D_j \, , \quad
  C_{ij}^a \, = \, f^{abc} T_i^b T_j^c \, , \nonumber \\
  L_i = \log \big( \mu^2 |z-z_i|^2 \big) , \quad
  L_{ij} = \log \big( \mu^2 |z_i-z_j|^2 \big) \, ,
\end{gather}
and we build the antisymmetric combination $K_{ij} = D_i L_j - D_j L_i$. Details of
the calculation will be presented in~\cite{Magnea:2027}. The result can be expanded
in powers of $\epsilon$, using $\eta \sim 1/\epsilon$, and assuming the scaling 
$\delta \sim \epsilon$. This gives
\beq
\label{eq:F1general}
  \cJ_{n,1}^a & = & {\rm i} \, \frac{1 + 2 \rho_{j_1}}{2 \delta} \sum_{i<j} 
  C_{ij}^a \Zij + \frac{\CA}{4\delta}\rho_{\lambda_1} 
  \big( 2 \rho_{j_1} -  \rho_{\lambda_1} \big) \cJ_{n,0}^a \nonumber \\
  & & \hspace{-5mm} + \, \frac{\rm i}{2}\sum_{i<j} C_{ij}^a
  \Big[ \big( 1 + \rho_{\lambda_1} \big) L_{ij} \Zij
  + \big( 2 \rho_{j_1} - \rho_{\lambda_1} \big) K_{ij} \Big] \nonumber \\
  & & \hspace{-5mm} + \, \frac{\CA}{4} \rho_{\lambda_1} 
  \big( 2 \rho_{j_1} - \rho_{\lambda_1} \big) \sum_i D_iL_i T_i^a \nonumber \\
  & & \hspace{-5mm} + \, \frac{\CA}{4} \rho_{\lambda_1} 
  \big( 4 \rho_{j_1} - 3 \rho_{\lambda_1} \big)
  \cJ_{n,0}^a + \Ord(\delta) \, .
\eeq
We note that terms in the last line, proportional to the tree-level current at $\Ord(\delta^0)$, 
are affected by the scale choice, and can be shifted by a rescaling of $\mu$. To compare 
\eq{eq:F1general} with the bulk result, we need to distinguish correlated contributions 
(connecting two distinct hard insertions) from uncorrelated terms. To this end, we use 
the identity
\beq
\label{Kid}
  K_{ij} \, = \Zij (L_i + L_j) - (D_i L_i - D_j L_j) \, , 
\eeq  
and we enforce colour conservation, $\sum_i T_i^a = 0$: when the colour operators
act on a gauge singlet, and for arbitrary local quantities $v_i$, this implies
\beq
\label{eq:conservation}
  \sum_{i<j} C_{ij}^a (v_i - v_j) \, = \, - {\rm i} \, \frac{\CA}{2} \sum_i T_i^a v_i \, .
\eeq
Applying this in \eq{Kid}, we can reconstruct the angle-dependent logarithm that characterizes 
the bulk result,
\beq
\label{anglelog}
  \cL_{ij} \, = \, \log \frac{|\Zij|^2}{\mu^2}
  \, = \, L_{ij} - L_i - L_j \, .
\eeq
\eq{eq:F1general} now becomes
\beq
\label{eq:F1colour}
  \cJ_{n,1}^a
  & = & \frac{\rm i}{2} \sum_{i<j} C_{ij}^a\Zij
  \Big[ \big( \rho_{\lambda_1} - 2 \rho_{j_1} \big) \cL_{ij}
  + \big( 1 + 2 \rho_{j_1}  \big) L_{ij} \Big] \nonumber \\
  & + & \frac{\CA}{4} \big( \rho_{\lambda_1} - 2 \rho_{j_1} \big) 
  \big( 1 - \rho_{\lambda_1} \big) \sum_i D_i L_i T_i^a \nonumber \\
  & + & \frac{\CA}{4 \delta}
  \big( 1 + \rho_{\lambda_1}\big) \big( 1 + 2 \rho_{j_1} - \rho_{\lambda_1} \big)
  \cJ_{n,0}^a \nonumber \\
  & + & \frac{\CA}{4} \rho_{\lambda_1} \big( 4 \rho_{j_1} - 3 \rho_{\lambda_1} \big)
  \cJ_{n,0}^a + \Ord(\delta) \, ,
\eeq
where again the last line has scale dependence. We can now match \eq{eq:F1colour} to the 
one-loop bulk result, which was derived in~\cite{BernDelDucaKilgoreSchmidt:1999,
CataniGrazzini:2000}, and was studied in celestial coordinates in~\cite{MagneaZunino:2026}. 
The one-loop bare bulk current for a positive-helicity gluon, normalized to \eq{eq:expansion0}, 
is given by
\beq
\label{eq:bulk}
  J_{n, 1}^a \, = \, {\rm i} \, \frac{\alpha_s}{4 \pi} \,
  C_1 (\epsilon) \sum_{i \neq j} C_{ij}^a \Zij
  \left(\Omega_q |\Zij|^2\right)^\epsilon \, ,
\eeq
where
\beq
\label{eq:bulk2}
  C_1(\epsilon) = - \frac{e^{\epsilon\gamma_E}}{\epsilon^2}
  \frac{\Gamma^3(1-\epsilon)\Gamma^2(1+\epsilon)}{\Gamma(1-2\epsilon)}
  = - \frac1{\epsilon^2} + {\cal O}(\epsilon^0) \, ,
\eeq
where for simplicity we are omitting unitarity phases, which do not affect our results.
In \eq{eq:bulk}, $\Omega_q = \mu_{\rm b}^2/(2\omega_q^2)$ is the ratio of the bulk 
renormalization scale $\mu_b$ to the soft light-cone energy $\omega_q$. The double 
pole arises from the superposition of soft and collinear singularities in the bulk 
loop integral: the expansion in $\epsilon$ of \eq{eq:bulk} then gives a single IR 
pole accompanied by the angle-dependent logarithm $\cL_{ij}$. The free-boson 
construction~\cite{Magnea:2021} requires
\beq
\label{eq:K}
  \eta \, = \, - K(\alpha_s,\epsilon) \, = \, \frac{\alpha_s}{\pi} K_1(\epsilon) +
  \left( \frac{\alpha_s}{\pi} \right)^2 K_2 (\epsilon) + \ldots
\eeq
where $K$ is the integrated light-like cusp function familiar from QCD infrared evolution 
(see, for example,~\cite{KorchemskyRadyushkin:1987,Collins:1989bt,Magnea:1990zb,Korchemskaya:1996je,
Magnea:2001}), and $K_1 (\epsilon) = -1/(2 \epsilon)$. This choice matches the celestial 
theory to the dipole factor for the non-radiative amplitude: applying the same matching 
to the radiative case tests the consistency of the two celestial descriptions.

Imposing the absence of the terms proportional to $L_{ij}$ and $\sum_i D_i L_i T_i^a$
in the single pole from \eq{eq:F1colour}, and requiring the correct coefficient of the 
angular logarithm $\cL_{ij}$, uniquely fixes the ratios in \eq{normconst} to
\beq
\label{eq:ratios}
  \rho_{\lambda_1} \, = \, 1 \, , \qquad \rho_{j_1} \, = \, -\frac12 \, ,
\eeq
or equivalently $\lambda_1 = \kappa$ and $j_1 = -\kappa/2$. With these
values, the celestial result, through $\Ord(\delta^0)$, gives
\beq
\label{finolo}
  \eta \cJ_{n,1}^a
  \, = \, {\rm i} \, \frac{\alpha_s}{4\pi} \sum_{i\ne j} C_{ij}^a \Zij
  \left[ \frac{1}{\epsilon\delta} - \frac{\cL_{ij} + c_1}{\epsilon} \right]
  + \Ord\!\left( \epsilon^0 \right) , \,\,
\eeq
where we used \eq{eq:conservation} to rewrite the term proportional to the
tree-level current in \eq{eq:F1colour}. We note the following.
\begin{itemize}
\item The double pole matches exactly the bulk result with the choice $\delta = - \epsilon$,
consistent with the fact that the celestial divergence is UV, while the bulk poles are of IR
origin.
\item The correlated, angle-dependent single pole in \eq{eq:bulk} is recovered exactly, and
it does not depend on the specific choice for the celestial regulator.
\item The uncorrelated contribution to the single pole is a regularization-dependent constant
$c_1$, and it is proportional to the tree-level current. In this regard, we note that the 
renormalized bulk current also contains a term proportional to the tree-level current, which 
depends on the renormalization scheme.
\item Finite terms at ${\cal O}(\epsilon^0)$ and beyond require a more detailed matching
of the bulk and boundary regularizations, a study which we leave to future work.
\end{itemize}


\section{Beyond one loop}
\label{BeyOLo}
\vspace{-3mm}


Our results so far reproduce the double pole and the colour-correlated single pole 
of the bulk soft current, with a celestial cubic interaction matching the WZW expansion, 
up to the field normalization $\kappa$. On the other hand, the current in \eq{eq:current} 
needs a bilinear term with the correct WZW normalization (in units of $\kappa$), but with 
the wrong sign. This is suggestive, and in order to go further we need to push the analysis 
to the two-loop level. The bulk two-loop current is fully known~\cite{Dixon:2020}, and 
it starts with a quadruple pole, $\epsilon^{-4}$, involving two collinear singularities: 
this is consistent with our expectations at order $\kappa^5$ in the celestial theory, 
where two poles will be provided by UV divergences regulated by $\delta = - \epsilon$. 
This means, however, that low-order bulk poles (starting at $\Ord(\epsilon^{-2})$) will 
strongly depend on the details of the celestial regulator. Fortunately, the celestial 
expressions for quartic and cubic poles at two loops are relatively easy to derive, and 
they are sufficient to fix unambiguously the relevant ratios, $\rho_{\lambda_2} \equiv 
\lambda_2/\kappa^2$ and $\rho_{j_2} \equiv j_2/\kappa^2$. 

The calculation at order $\kappa^5$ involves 19 coupling sectors (in the sense of 
Table~\ref{tab:sectors}), but we need to keep only UV poles. Importantly, at this order 
the celestial counterpart of $J_{n, 2}^a$ is the combination $\widehat{\cJ}_{n, 2}^a = 
K_1^2 (\epsilon) \cJ_{n, 2}^a + K_2(\epsilon) \cJ_{n, 1}^a$. For the quartic pole 
in $\epsilon$ we get
\beq
\label{quartpole}
  \widehat{\cJ}_{n, 2}^a & = & \frac{\CA^2}{384 \epsilon^4}
  \Big[17 - 18 \rho_{\lambda_2} + \rho_{\lambda_2}^2 \nonumber \\
  & & \hspace{1cm} + \, 6 \big( 13 - \rho_{\lambda_2} \big) \rho_{j_2} 
  \Big] \cJ_{n, 0}^a + \Ord(\epsilon^{-3}) \, .
\eeq
Remarkably, this reproduces exactly the bulk result for the quadruple pole, $J_{n, 2}^a =
\CA^2 J_{n, 0}^a/(32 \epsilon^4) + \Ord(\epsilon^{-3})$, at the WZW point, and with the 
correct sign for the quartic coupling of the action, {\it i.e.} for $\rho_{\lambda_2} = 1$ 
and $\rho_{j_2} = 1/6$. 

In order to verify that this is the only solution, we need to consider the triple pole. The 
expression for the relevant coefficient is too long to be reported here (see~\cite{Magnea:2027}), 
and it involves several colour structures: however, at the matching point $\delta = - \epsilon$, 
$\lambda_2 = \kappa^2$, $j_2 = \kappa^2/6$, one finds
\beq
\label{eq:two-loop-laurent}
  \widehat{\cJ}_{n, 2}^a \, & = & \ \frac{\CA^2}{32\epsilon^4} \cJ_{n, 0}^a +
  \frac{\CA}{8\epsilon^3} \bigg[ {\rm i} \sum_{i<j} C_{ij}^a \Zij \cL_{ij}\notag \\
  &&\hspace{85pt}+
  c_2 \, \cJ_{n, 0}^a \bigg] + \Ord(\epsilon^{-2}) \!\, , \,\, 
\eeq
where $c_2$ is a constant, depending on the choice of scale and regularization scheme 
both in the bulk and on the boundary (note that the matching $\eta = -K(\alpha_s, \epsilon)$ 
in renormalized bulk perturbation theory involves the $\beta$-function coefficient $b_0$ at 
$\Ord(\alpha_s^2)$). \eq{eq:two-loop-laurent} reproduces exactly the colour-correlated triple 
pole of the bulk current~\cite{Dixon:2020}, and uniquely fixes our matching point at $\Ord(\kappa^2)$.

The coefficients of double and single poles in the two-loop bulk current cannot be unambiguously 
reconstructed without a more detailed matching of bulk and boundary regularizations. We note 
however that a preliminary analysis~\cite{Magnea:2027} shows that the colour structures arising
from the celestial theory match the bulk ones, including colour tripoles arising for the first 
time at this order; furthermore, the kinematic dependence of both double and single poles is 
expressed in terms of single-valued harmonic polylogarithms~\cite{Brown:2004} of appropriate
weights, as is the case for the bulk result~\cite{Dixon:2020}.


\section{A WZW interpretation}
\label{WZW}
\vspace{-3mm}


Our result for the interacting celestial theory can directly be understood as a perturbative
WZW model, with an unconventional field normalization given by $\kappa$. Indeed, parametrizing
the $SU(N)$ group matrix as $U(z, \bar z) = {\rm e}^{{\rm i} \kappa T^a \phi_a(z, \bar z)}$,
the perturbative expansion of the standard WZW action~\cite{Witten:1984,deWit:1993,Besken:2018zro} in powers
of $\kappa$ gives precisely \eq{EffAct}, up to an overall power of $\kappa^2$, which can be 
reabsorbed in the field normalization, leaving behind our matched values for $\lambda_1$ and 
$\lambda_2$. Importantly, the choice $\lambda_1 = +\kappa$, dictated by our matching, picks
a specific orientation for the Wess-Zumino term in the action. If however we consider the
affine current for this WZW action,
\beq
\label{affcurr}
  J_{\rm aff} \, = \, - \frac{\rm i}{\kappa} U^{-1} \partial U \, ,
\eeq
expanding in $\kappa$ will give $j_1 = + \kappa/2$, with the opposite sign with respect to our 
result. Consistently, for this choice ($\rho_{j_1}=+1/2$), all non-holomorphic dependence on 
the current insertion point cancels in \eq{eq:F1colour}, as expected from the affine Ward identity.
Changing the sign of the linear term in $\kappa$ can be achieved by defining a rotated current
\beq
\label{eq:rotation}
 J_{\rm rot} \, = \, U J_{\rm aff} U^{-1} \, = \, - \frac{\rm i}{\kappa} (\partial U) U^{-1} \, .
\eeq
The expansion of \eq{eq:rotation} in powers of $\kappa$ gives precisely \eq{eq:current} at
our matching point, with the correct sign of the bilinear term. \eq{eq:rotation} can be viewed
as an expression for the same current in a rotated colour frame: however, importantly, this 
rotation is not a constant change of colour basis, but depends locally on the dynamical 
fields. Vertex operators then have non-trivial correlations with the local frame rotation.
This means that the rotated current does not obey the affine Ward identity~\cite{GoddardOlive:1986},
and in particular is not required to be holomorphic. The correlator $\cJ_n^a$, in fact, breaks 
holomorphic factorization, while the same correlator with the affine current does not. We note
that possible connections between the celestial representation of non-abelian theories and 
WZW models have been proposed before, in different contexts (see for example~\cite{Cheung:2017,
KapecMitra:2022,Nastase:2022,Ogawa:2024nhx,Ageev:2026rvm}): we believe that our results will 
help to make this connection more precise. In particular, the implications of our findings 
for virtual corrections to soft factors are left to future work.


\section{Conclusions}
\label{Conclu}
\vspace{-3mm}


We have shown that an interacting theory of celestial adjoint scalars, with an action 
matching a WZW model up to quartic interactions, precisely reproduces infrared-singular
contributions to the non-abelian soft-gluon current at one loop, including all colour 
correlations and the complete angular dependence, as well as leading and colour-connected 
next-to-leading infrared poles at two loops. The soft-gluon bulk current arises from a 
normalized correlator of vertex operators representing hard particles, with the insertion 
of a colour-rotated version of the WZW affine current: this field-dependent rotation 
breaks holomorphic factorization, reproducing the bulk result. Bulk collinear divergences 
arise as ultraviolet poles in the celestial theory, which we regulate dimensionally. 
Matching to the bulk uniquely fixes the link between bulk and boundary dimensions, but 
subleading bulk poles are affected by the specific prescription chosen for non-singular 
terms in the celestial regulator. In this regard, it should be noted that also the bulk 
current is not {\it per se} a physical observable, but depends on how IR divergences are 
regulated. Our matching procedure relies upon the connection between the field normalization 
in the WZW model and the strong coupling in the bulk, established in Ref.~\cite{Magnea:2021},
linking virtual corrections and real radiation. These results pave the way for concrete 
applications of the celestial approach as a computational tool for high-order perturbative 
calculations of non-abelian scattering amplitudes, and point towards deeper all-order insights 
in the infrared structure of perturbative gauge theories.

\begin{acknowledgments}
\bigskip
\paragraph{Acknowledgments} Claude Code (with models up to Opus 5.5), and Codex (with models up to Sol 6.2) were used to write and run code, carry out exploratory calculations and consistency checks; the authors take full responsibility for all results.
\end{acknowledgments}

\bibliography{celestial_current_prl}


\end{document}